\documentclass[superscriptaddress,twocolumn,preprintnumbers,amsmath,amssymb,floatfix,aps,prb]{revtex4-2}
\usepackage[english]{babel}
\usepackage[colorlinks=true, allcolors=blue]{hyperref}
\usepackage{graphicx,tabularx}
\usepackage[version=3]{mhchem} 
\usepackage{amssymb}
\usepackage{dcolumn}
\usepackage{color}
\usepackage[mathcal]{euscript}
\usepackage{float}
\usepackage{siunitx}

\definecolor{gray0}{gray}{0.0}
\definecolor{gray64}{gray}{0.25}
\definecolor{gray128}{gray}{0.5}
\definecolor{gray192}{gray}{0.75}
\definecolor{gray255}{gray}{1.0}

\renewcommand{\thesection}{\arabic{section}}
\renewcommand{\thesubsection}{\thesection.\arabic{subsection}}

\newcommand{\review}[1]{#1}

\begin{document}

\title{A First-Principles Study of the Orientation induced Effective Carrier Mass Anisotropy in FAPbI$_3$} 
\author{Bram Makowski}
\affiliation{Hasselt University, Institute for Materials Research (IUMAT), Quantum \& Artificial inTelligence design Of Materials (QuATOMs), Martelarenlaan 42, B-3500 Hasselt, Belgium}
\author{Aslihan Babayigit}
\affiliation{Hasselt University, Institute for Materials Research (IUMAT), Martelarenlaan 42, B-3500 Hasselt, Belgium}
\affiliation{imec, IUMAT, Wetenschapspark 1, B-3590 Diepenbeek, Belgium} 
\affiliation{Energyville, IUMAT, Thor Park 8320, 3600 Genk, Belgium}
\author{Jonathan Parion}
\affiliation{Hasselt University, Institute for Materials Research (IUMAT), Martelarenlaan 42, B-3500 Hasselt, Belgium}
\affiliation{imec, IUMAT, Wetenschapspark 1, B-3590 Diepenbeek, Belgium} 
\affiliation{Energyville, IUMAT, Thor Park 8320, 3600 Genk, Belgium}
\affiliation{Department of Electronics and Information Systems, Ghent University, Technology Park 126, 9052 Zwijnaarde, Belgium}
\author{Bart Vermang} 
\affiliation{Hasselt University, Institute for Materials Research (IUMAT), Martelarenlaan 42, B-3500 Hasselt, Belgium}
\affiliation{imec, IUMAT, Wetenschapspark 1, B-3590 Diepenbeek, Belgium} 
\affiliation{Energyville, IUMAT, Thor Park 8320, 3600 Genk, Belgium}
\author{Danny E. P. Vanpoucke}
\affiliation{Hasselt University, Institute for Materials Research (IUMAT), Quantum \& Artificial inTelligence design Of Materials (QuATOMs), Martelarenlaan 42, B-3500 Hasselt, Belgium}
\affiliation{imec, IUMAT, Wetenschapspark 1, B-3590 Diepenbeek, Belgium}
\email[Corresponding author: ]{Danny.Vanpoucke@UHasselt.be}
\date{\today}


\begin{abstract}
Organic-inorganic perovskites such as FAPbI$_3$ show great potential for solar applications. They have an experimental band gap close to the ideal band gap for single junction applications that can surpass the Shockley--Queisser efficiency limit. This also makes them potentially interesting materials as a middle cell in triple junction solar cells. Despite this strong interest, their electronic structure, specifically carrier mobilities, remains insufficiently explored. Recent experiments have shown that the formamidinium (FA) orientation in the host lattice becomes nearly isotropic above $285$K, resulting in an ensemble of orientations. In this study, we investigate the electron and hole masses for three distinct FA orientations using Density Functional Theory (DFT). These effective masses give insight into the mobility of the charge carriers as they are inversely related. Our calculations reveal a significant variation in the electron and hole masses depending on both the FA orientation and the high-symmetry direction considered in the Brillouin zone. This combined dependence leads to electron and hole masses for a real system as a weighted average over real and reciprocal space orientations. Furthermore, we show that the conduction band minimum consists of three closely positioned bands, and assume that an electron could also be excited to the higher bands under normal working conditions. We find that the curvature of the bands and their splitting varies with FA orientation, adding to the complexity of calculating electron masses in FAPbI$_3$. Under these considerations, we predict an effective hole mass of $0.272$($0.228$\review{/$0.504$}) $m_0$ and electron mass of $0.393$($0.143$\review{/$0.209$}) $m_0$ using PBE(+SOC\review{/+SOC+U}). 
\end{abstract}


\maketitle

\section{Introduction}\label{sec:Intro}
Organic-inorganic perovskites (OIP) have received significant attention because of their unique set of opto-electronic properties such as their ambipolarity, high absorption coefficient, long carrier diffusion length, sharp absorption edge, high tolerance for defects and tuneable band gap\cite{Theemergenceofperovskitesolarcells}, specifically as photovoltaic layer in solar cells due to their favorable band gap and high electron-hole mobilities.\cite{Theemergenceofperovskitesolarcells, low-costsemiconductorsBrenner2016, mobilities2017} Two widely studied OIP are Formamidinium (FA) Lead Iodide (FAPbI$_3$) and Methylammonium (MA) Lead Iodide (MAPbI$_3$), where the A cation of the $ABX_3$ perovskite structure consists of either the small FA or MA molecule. MAPbI$_3$ is the archetypal hybrid perovskite serving as a reference system for understanding structure and properties of OIPs. From this structure, FAPbI$_3$ later emerged as the bigger FA cation stabilizes the perovskite structure leading to superior charge transport properties and higher thermal stability while having a band gap (1.45-1.53 eV) that is slightly lower than that of MAPbI$_3$ (1.58 eV).\cite{Liu:AdvFunctMat2017,WangPan:JPhysChemLett2017,ZhengZiwei:ChemSci2022_FAPbIvsMAPbI, HellmanT:JMatChemC19_MAPbI3_bandgap,HuJ:SolarPRL23} This makes making FAPbI$_3$ a better candidate material for single junction photovoltaic applications that can surpass the Shockley--Queisser efficiency limit,\cite{Liu:AdvFunctMat2017, Kontos:JPCC2020, WangPan:JPhysChemLett2017} as well as an interesting candidate for the middle cell in triple junction solar cells. 
The charge transport properties of these materials are intrinsically linked to their electronic structure. In particular, carrier mobilities in lead halide perovskite originate from the curvature of the valence and conduction bands. This curvature determines the electron and hole effective masses, which in turn determines the mobilities directly. In FAPbI$_3$ the interaction between the Pb-I framework and the FA cation is modified by the orientation of the FA cation. Thus, understanding the charge transport and effective masses requires the examination of the electronic structure and its curvature in FAPbI$_3$.
The organic A-site cations in hybrid lead halide perovskite are weakly bound within the inorganic Pb-I framework through H-bonds. They are therefore not locked into a single orientation. As FA and MA are small, weakly bonded cations, they can be present with different orientations, modifying the electronic structure.\cite{Wang:PCCP2024_FAorient} In previous theoretical studies of the electronic structure of FAPbI$_3$, mainly the $\langle100\rangle$ orientation of FA was considered. This choice traces back to the work of Carignano \textit{et al.}, who suggested, based on a molecular dynamics study, that the $\langle100\rangle$ orientation is the dominant orientation of the FA cation.\cite{MDsimulationsFA} However, more recent experimental work demonstrates the rotation of the FA molecule becomes isotropic above $285$K.\cite{isotropicFA} Because the FA cation can occupy many different orientations, a more complete electronic structure should incorporate an ensemble of FA orientations. Furthermore, in a recent study by Wang \textit{et al.}\cite{Wang:RScAdv2020_SOC} on the optical properties of FAPbI$_3$ with FA directed along the $\langle100\rangle$ orientation, it was shown that the electron and hole effective masses differ significantly between high-symmetry orientations of the first Brillouin zone (BZ). The observed difference in electron and hole effective masses between high-symmetry orientations shows that these are not isotropic and need to be evaluated individually. In addition, they also showed a dependence of these values on the incorporation of spin-orbit coupling (SOC). In further work, Wang \textit{et al.}\cite{Wang:PCCP2024_FAorient} studied the rotation of FA in multiple orientations and the effect on the electronic structure. This also revealed the influence of the orientation of FA on the electronic structure and its charge transport. However, Wang \textit{et al.}\cite{Wang:PCCP2024_FAorient} did not consider SOC in their work, and only took the first conduction band into account, without making a distinction between the different high-symmetry directions.\\
To get a broader understanding of the electronic structure, each of these three aspects need to be considered simultaneously. While the FA cation rotates almost freely above $285$K, at lower temperatures or in constrained environments like thin films, certain orientations are more stable.\cite{A-cation_thin_films} Films grown with specific facets correlate with preferred FA orientations because the lattice symmetry influences how FA sits inside the cage. So, even though the FA orientation is not the same as lattice orientation, it is still critical as it introduces local anisotropy inside an otherwise cubic lattice, and may explain why experimental mobilities vary so much between samples with similar lattice orientation but different processing conditions.\\

\indent In this work, we investigate and compare the three aspects which influence the electron and hole mobilities of FAPbI$_3$: (i) the FA orientation in the lattice, (ii) the high-symmetry direction considered in the BZ, and (iii) the presence of three conduction bands near the conduction band minimum. To aid understanding, we limit ourselves to the three main
crystallographic directions $\langle100\rangle$, $\langle110\rangle$, and $\langle111\rangle$ from FA, and to the $\Gamma-R$, $M-R$, and $X-R$ high-symmetry lines of the BZ. By combining the insights of the three contributing factors, it is possible to gain a more complete understanding of the electron and hole mobility in FAPbI$_3$.
\begin{figure}[t!]
    \includegraphics[width=0.5\textwidth]{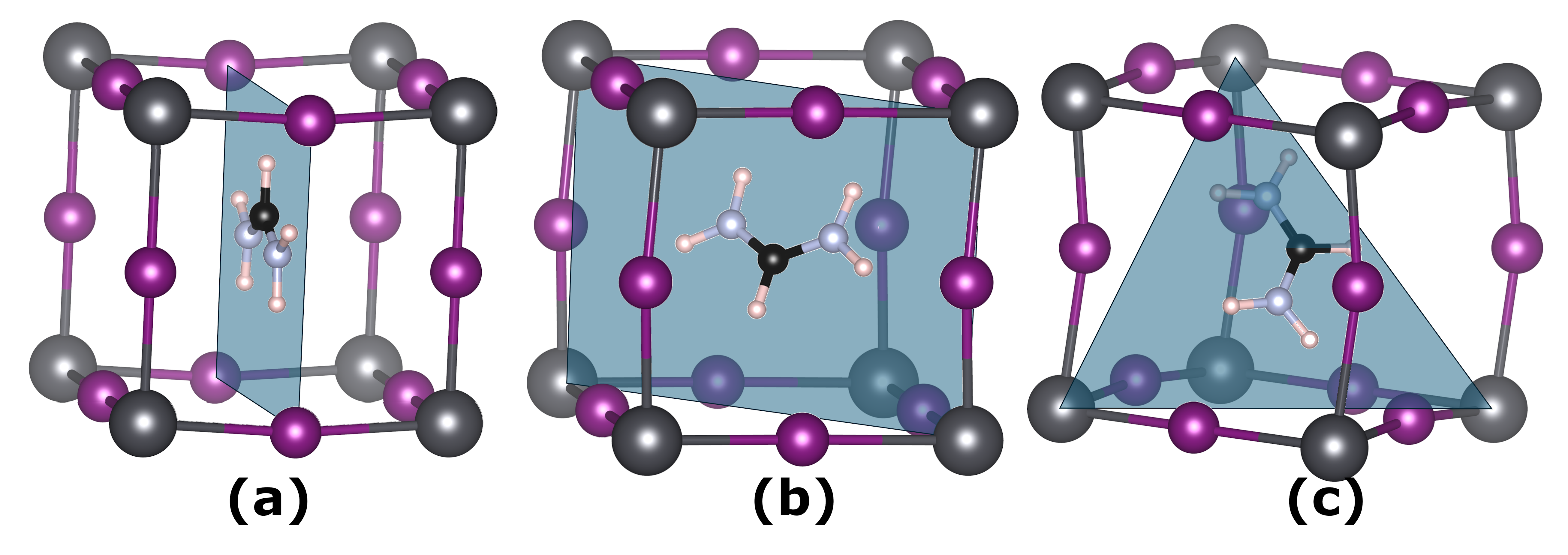}
    \caption{Different orientations of the FA cation in FAPbI$_3$:  (a) $\langle100\rangle$, (b) $\langle110\rangle$ and (c) $\langle111\rangle$ orientation.}
    \label{fig:all_directions}
\end{figure}

\begin{figure}[!tb]
    \includegraphics[width=0.5\textwidth]{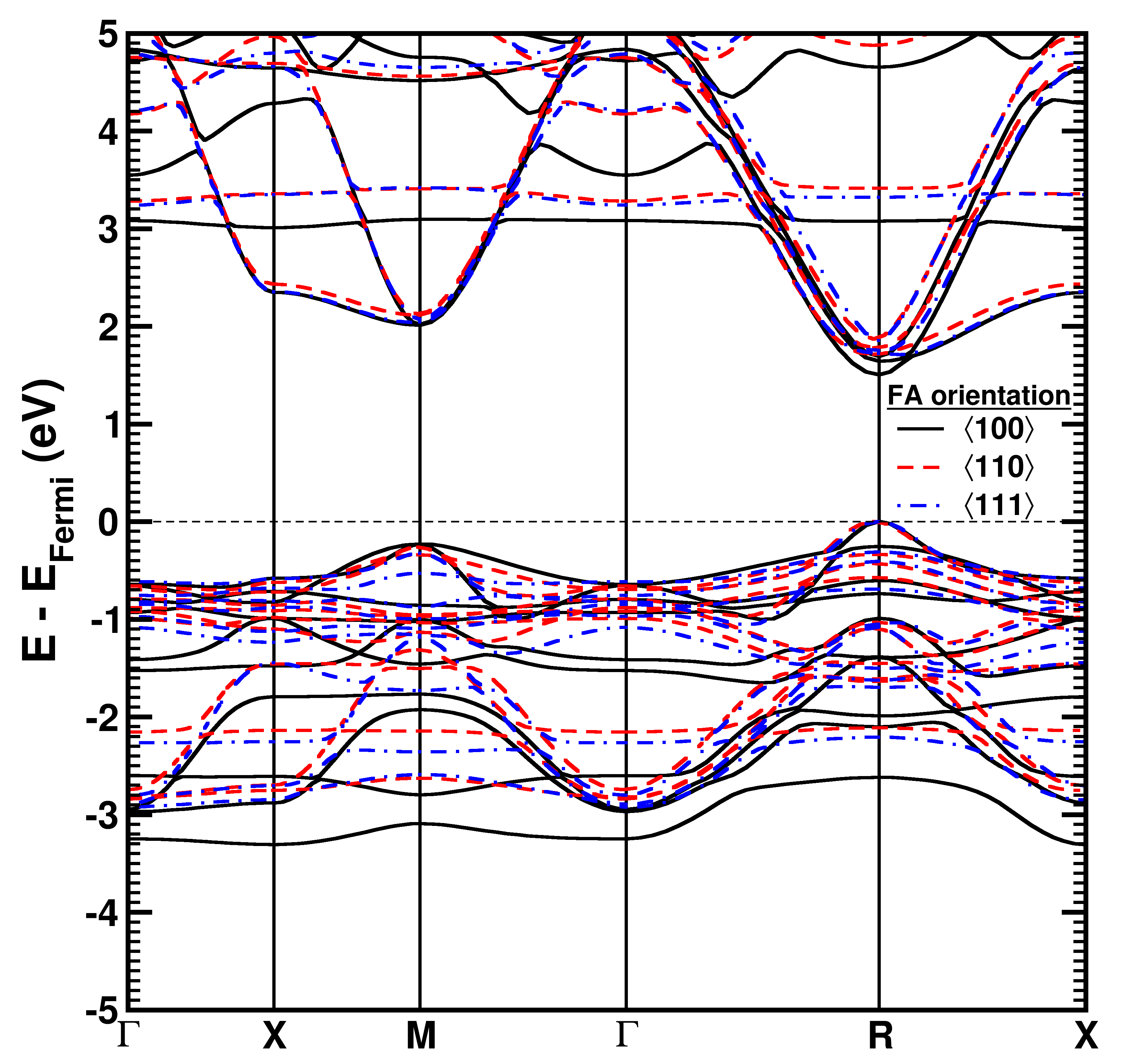}
    \caption{Electronic band structure of FAPbI$_3$ with the FA cation directed along the $\langle100\rangle$ (solid black), $\langle110\rangle$ (dashed red), and $\langle111\rangle$ (dash-dot blue) crystallographic orientations.}
    \label{fig:all_bandgaps}
\end{figure}

\section{Methodology}\label{sec:method}
\textit{Ab initio} calculations are performed using the Vienna Ab initio Simulation Package (VASP) version 6.5.0, using the projector augmented waves method.\cite{abinitiototal-energycalculations} The valence electrons are described using the exchange-correlation functional as formulated by Perdew, Burke, and Ernzerhof (PBE), and implemented in version 64 of the VASP potential set.\cite{PBE} During structure optimization, an energy convergence criterion of $10^{-6}$ eV is chosen with the SCF convergence criterion set to $10^{-8}$ eV. This results in the maximal remaining forces on a single atom after structure optimization to be below $5$ meV/\AA. \review{The kinetic energy cut-off is chosen at $600$ eV and a Monkhorst-Pack type K-point mesh of $8\times8\times8$ points was chosen for Brillouin zone integration, based on the convergence behavior shown in Supplemental Information figure SI.1. For the kinetic energy cut-off, a convergence criterion of $<5$ meV/atom is considered sufficient,\cite{BosoniVanpouckeDEP:NatRevPhys2023} while a tighter criterion of $1$ meV for the full system is used for the k-point convergence. The latter is chosen to have an improved sampling of the entire Brillouin zone as the conduction band minimum and valence band maximum are not located at the $\Gamma$ point.}\ As our model contains the heavy Pb and I atoms, we investigated the impact of SOC, which incorporates the relativistic effects of heavy elements in the system. Note however that, as shown in previous studies, the use of SOC results in a significant underestimation of the calculated band gap, which we also observe.\cite{Wang:RScAdv2020_SOC} \review{The computed band gap of $\sim 0.5$–$0.7$ eV for PBE+SOC is much smaller than the experimental value of $1.45$-$1.53$ eV.\cite{Liu:AdvFunctMat2017, WangPan:JPhysChemLett2017, ZhengZiwei:ChemSci2022_FAPbIvsMAPbI, HellmanT:JMatChemC19_MAPbI3_bandgap, HuJ:SolarPRL23} In contrast, our calculated PBE values of $1.5$-$1.7$ eV, presented in Table~\ref{tab:Metingen_bandgap}, are in very good agreement with the experimental observation. Since SOC, which is physically relevant for the current perovskite system, deteriorates the agreement with experiment, we also considered the use of an on-site effective Hubbard U correction. As the valence and conduction bands show strong Pb and I $p$-state contributions, the effective U is applied on those. The use of a +U correction on $p$-states has in the past been successfully applied on other group IV elements,\cite{VanpouckeDEP:DiamRelatMater2017} and the similar MAPbI$_3$ system.\cite{WelchE:AIPAdvances_MAPbI+U} As no parameterization exists for PBE+SOC studies of FAPbI$_3$, we performed such a parameterization (\textit{cf.}, Supplemental Information figure SI.4), and found an effective U$=9$ eV on the Pb $p$-states (and U$=0$ eV on the I $p$-states) to reproduce the experimental band gap. Using these values PBE+SOC+U calculations are performed, including a structure optimization of the atomic coordinates. The resulting band gap for our PBE+SOC+U calculations, presented in Table~\ref{tab:Metingen_bandgap}, remains in good agreement with the experimental observation.\\ 
}
In this work, three orientations of the FA cation are considered, and the FAPbI$_3$ system is modeled using a single unit cell to obtain pure electronic structures. The FAPbI$_3$ models with the $\langle100\rangle$ and $\langle111\rangle$ oriented FA are taken from the work of Weller \textit{et al.}\cite{Weller2015} and Wang \textit{et al.}\cite{Wang:RScAdv2020_SOC}, respectively. Note that Wang \textit{et al.} obtained their structure by rotating the FA cation in the structure of Weller \textit{et al.} from the $\langle100\rangle$ to the $\langle111\rangle$ orientation. In this work, we created the $\langle110\rangle$ orientation by rotating the FA cation in the structure of Weller \textit{et al.} from the $\langle100\rangle$ orientation. The three models are fully relaxed under the constraint of a cubic cell shape, meaning that the cell shape does not change but atom positions can relax, using both PBE and PBE+SOC. For the PBE+SOC+U case, the system volume was fixed at the PBE+SOC value. The resulting models (PBE) are shown in Fig.~\ref{fig:all_directions}, with the final PBE structures available as cif-files in Supplemental Information. The associated structure properties are presented in Supplemental Information Table~SI.I. Although the different models give rise to a cubic lattice, the lattice parameter, $a$, varies slightly ($<1$\%) around $6.50$ \AA\ for the different FA orientations. The inclusion of SOC furthermore gives rise to a slight increase in the lattice parameters. Additionally, the Pb-I-Pb bonds deviate from $180^{\circ}$ as expected in the inorganic sub-lattice. This deviation is related to the FA orientation. Finally, we note that after structure optimization, the FA cations are no longer perfectly positioned in-plane in case of $\langle110\rangle$ and $\langle111\rangle$ oriented FA. For the former, the main axis of the FA molecule is located in the $\langle110\rangle$ plane, with the molecule rotated almost $30^{\circ}$ around its main axis. For the latter, the main axis of the FA molecule is slightly tilted in the $\langle110\rangle$ plane with regard to the $\langle111\rangle$ axis. Rotating the FA molecule back into the plane and re-optimizing, starting from the pre-optimized equilibrium volume, the structure returns to the same final geometry, showing the tilted structure to be a local minimum of the Potential Energy Surface (PES), with the in-plane variant to be about $70$ meV less stable. Although these FA‑induced distortions are obtained from bulk calculations, they closely mirror trends observed in real thin films. Experimental work has shown that the Pb–I–Pb bond angles and local tilting of the inorganic cage are strongly influenced by the crystallographic orientation and microstructure of solution‑processed films. In particular, Hidalgo \textit{et al}.\cite{A-cation_thin_films} demonstrated that precursor composition and solvent/co‑solvent chemistry can selectively stabilize different crystallographic facets during growth, leading to measurable differences in A‑cation orientation and local octahedral distortion in FA‑ and Br‑based perovskites. This implies that variations in FA‑tilt and Pb–I–Pb bond geometry are not merely theoretical artifacts, but reflect structural degrees of freedom that are experimentally tuneable through processing. Consequently, the orientation‑dependent electronic behavior observed in our calculations provides a natural explanation for why nominally cubic FAPbI$_3$ thin films can exhibit significant sample‑to‑sample differences in mobility and anisotropy, even when their macroscopic lattice symmetry appears similar.

\begin{table*}[!tb] 
    \caption{Calculated direct band gap and position of conduction bands above the CBM at the $R$-point of FAPbI$_3$ using the PBE, PBE+SOC, and PBE+SOC+U methodology for the three FA orientations. Population fractions are determined using a Boltzmann distribution at room temperature for the different FA orientation, f$^{sym}_{FA}$, including the symmetry factor of the orientation (sym) and conduction band sets, f$_{CBM_x}$, per FA orientation.}
    \begin{ruledtabular}
    \begin{tabular}{lc|rcccccccc}
        Method & FA orientation & \multicolumn{1}{c}{E$_{rel}$} & sym & f$^{sym}_{FA}$ &  band gap & CBM+1 & CBM+2 & f$_{CBM_0}$ &f$_{CBM_1}$ &f$_{CBM_2}$ \\
               &                & \multicolumn{1}{c}{(meV)}     &  & (\%) &  (eV) & (meV) & (meV) & (\%) & (\%) & (\%)  \\
        \hline
        PBE & $\langle100\rangle$ & $0.0$    & $3$ & $15.8$ & $1.504$ & $137.3$ & $186.7$ & $99.5$ & $0.4$ & $0.1$ \\
        PBE & $\langle110\rangle$ & $-137.3$ & $6$ & $50.4$ & $1.711$ & $66.9$ & $157.4$ & $93.2$ & $6.6$ & $0.2$  \\
        PBE & $\langle111\rangle$ & $-139.7$ & $4$ & $33.9$ & $1.723$ & $32.5$ & $132.8$ & $78.0$ & $21.6$ & $0.4$  \\
        \hline
   PBE+SOC  & $\langle100\rangle$ & $0.0$    & $3$ & $15.8$ & $0.504$  & $1359.5$ & $1484.6$ & $100.0$ & $0.0$ & $0.0$ \\
   PBE+SOC  & $\langle110\rangle$ & $-139.0$ & $6$ & $50.6$ & $0.767$  & $1296.2$ & $1409.0$ & $100.0$ & $0.0$ & $0.0$ \\
   PBE+SOC  & $\langle111\rangle$ & $-137.8$ & $4$ & $33.6$ & $0.723$  & $1326.4$ & $1423.3$ & $100.0$ & $0.0$ & $0.0$ \\
        \hline
   PBE+SOC+U  & $\langle100\rangle$ & $0.0$    & $3$ & $14.5$ & $1.447$  & $1194.4$ & $1285.5$ & $100.0$ & $0.0$ & $0.0$ \\
   PBE+SOC+U  & $\langle110\rangle$ & $-174.6$ & $6$ & $52.6$ & $1.604$  & $1205.6$ & $1241.0$ & $100.0$ & $0.0$ & $0.0$ \\
   PBE+SOC+U  & $\langle111\rangle$ & $-156.6$ & $4$ & $33.0$ & $1.719$  & $1203.6$ & $1246.9$ & $100.0$ & $0.0$ & $0.0$ 
    \end{tabular}
    \end{ruledtabular}
    \label{tab:Metingen_bandgap}
\end{table*} 

\section{Results and Discussion}\label{sec:results}
\subsection{Electronic structure}
The electronic band structure is calculated for the three FA orientations (\textit{cf.}, Fig.~\ref{fig:all_bandgaps}) and presents some clear changes as a result of the FA orientation, in line with the results of Wang \textit{et al.}\cite{Wang:PCCP2024_FAorient}. Although the general structure is retained, the specific details at and near the R-point vary as is seen in Fig.~\ref{fig:all_bandgaps}. \review{Looking specifically at the band gap (\textit{cf.}, Table~\ref{tab:Metingen_bandgap}), variations up to $0.2$--$0.3$ eV are observed depending on the FA orientation. The PBE band gap of $1.504$ eV perfectly matches the experimental values of $1.45-1.53$ eV.\cite{Liu:AdvFunctMat2017, Kontos:JPCC2020, WangPan:JPhysChemLett2017} In contrast, the PBE+SOC value of $0.504$ eV shows a significant underestimation. However, this latter value is in very good agreement with the value of $0.5157$ eV reported by Wang \textit{et al.}\cite{Wang:RScAdv2020_SOC}, who also observe this underestimation.}\ Wang \textit{et al.} also hypothesizes that this discrepancy might be resolved by using a DFT-vdW+SOC+GW workflow.\cite{Wang:RScAdv2020_SOC} \review{In this work, we show that it can also be resolved using a DFT+SOC+U approach, applying a Hubbard U ($=9$ eV) correction only on the Pb $p$-states. Since the aim of this work is to provide understanding into the relative trends in the effective masses and anisotropy, these three methodologies (PBE, PBE+SOC, and PBE+SOC+U) are compared.}\\
Focusing on the $R$-point, we note that three bands are close to the conduction band minimum (CBM), which are located close to each other in energy when using the PBE functional (\textit{cf.}, Table~\ref{tab:Metingen_bandgap}). \review{Introduction of SOC shifts the CBM downward introducing a sizable splitting of over $1$ eV, which is almost fully retained when the band gap is opened up again using a Hubbard U correction.}\\
Using a Boltzmann distribution to determine the different populations, it is shown that at room temperature the different FA orientations have comparable populations, in line with the experimental observation of isotropic FA orientations.\cite{isotropicFA} Furthermore, for the $\langle110\rangle$ and $\langle111\rangle$ FA orientations, at the PBE level, also the CBM+1 and CBM+2 states have a non-negligible occupation. These occupations become vanishingly small \review{with PBE+SOC(+U). To understand this change, two energy differences must be distinguished. The band gap separates the valence band maximum from the conduction band minimum, with the room temperature population fractions in Table~\ref{tab:Metingen_bandgap} depending on the spacing of each conduction band relative to the lowest one. A change in band gap that does not preserve the relative distance within the conduction band will change the population fractions. For the $\langle111\rangle$ orientation, PBE places CBM+1 only $32.5$ meV above the CBM. This is close to the room temperature thermal energy of around $26$ meV, resulting in an estimated population fraction of $21.6\ \%$. With SOC(+U) the separation grows to $>1.2$ eV making the occupation negligible.}\ The presence of three closely spaced conduction‑band minima has direct implications for interpreting experimental mobility measurements. Techniques such as time‑resolved terahertz spectroscopy (TRTS) and time‑resolved microwave conductivity (TRMC) probe the early‑time, high‑energy carrier response, where electrons can transiently occupy higher‑lying CBM branches before thermalisation. This leads to an effectively non‑parabolic conduction band, which manifests experimentally as a frequency‑dependent mobility or an initially higher apparent mobility that relaxes as carriers cool into the true CBM. Such non‑parabolic signatures have been widely observed in hybrid lead‑halide perovskites and are typically attributed to polaron formation or anharmonic lattice motion. Our results indicate that band multiplicity may provide an additional intrinsic electronic contribution to this behavior. Furthermore, measurements such as Hall mobility (including CRPH \cite{Gunawan2019}) probe the long‑lived, thermally-relaxed carrier population, which predominantly resides in the lowest-energy CBM. In contrast, optical techniques (TRTS/TRMC) probe the carrier response prior to full relaxation. Consequently, differences between Hall and optical mobilities can naturally arise from the thermal redistribution among the CBM, CBM+1, and CBM+2 branches, particularly for the $\langle110\rangle$ and $\langle111\rangle$ orientations where thermal occupation of the higher bands is non‑negligible. This establishes conduction‑band multiplicity as a physically meaningful factor that links theoretical band‑structure predictions with experimentally-observed mobility discrepancies. As an additional test-case, we employed the r$^2$SCAN functional for the $\langle111\rangle$ FA orientation, using the PBE optimized geometry. Although the r$^2$SCAN functional increases the band gap to $2.04$ eV, the splitting between the CBM states at the $R$-point is similar to what is found at the PBE level (\textit{i.e.}, $34.4$ and $138.3$ meV, respectively) resulting in similar populations of $79.4$\%, $20.3$\%, and $0.3$\% for the CBM, CBM+1, and CBM+2, respectively.\\
Of the three considered FA orientations, the $\langle111\rangle$ case shows an interesting behavior around the $R$-point of the BZ (\textit{cf.}, Fig.~SI.3). For each of the directions in the BZ, an avoided crossing between the CBM and CBM+1 is observed, with the true CBM shifting slightly away from the $R$-point (range $0.003$--$0.011$ $a^{-1}$) for the $R-M$ and $R-X$ directions. For the CBM, the energy is reduced by $11.4$ and $15.5$ meV for the $R-M$ and $R-X$ directions, respectively, while for the CBM+1 state, the energy is reduced by $13.8$ and $2.9$ meV. The introduction of SOC(+U) gives rise to a small offset from the $R$-point ($<0.01 a^{-1}$) for both the VBM and CBMs, and an energy-shift of no more than a few tens of meV of the extrema. 

\subsection{electron and hole mobility}
\begin{figure}[!tb]
    \includegraphics[width=0.5\textwidth]{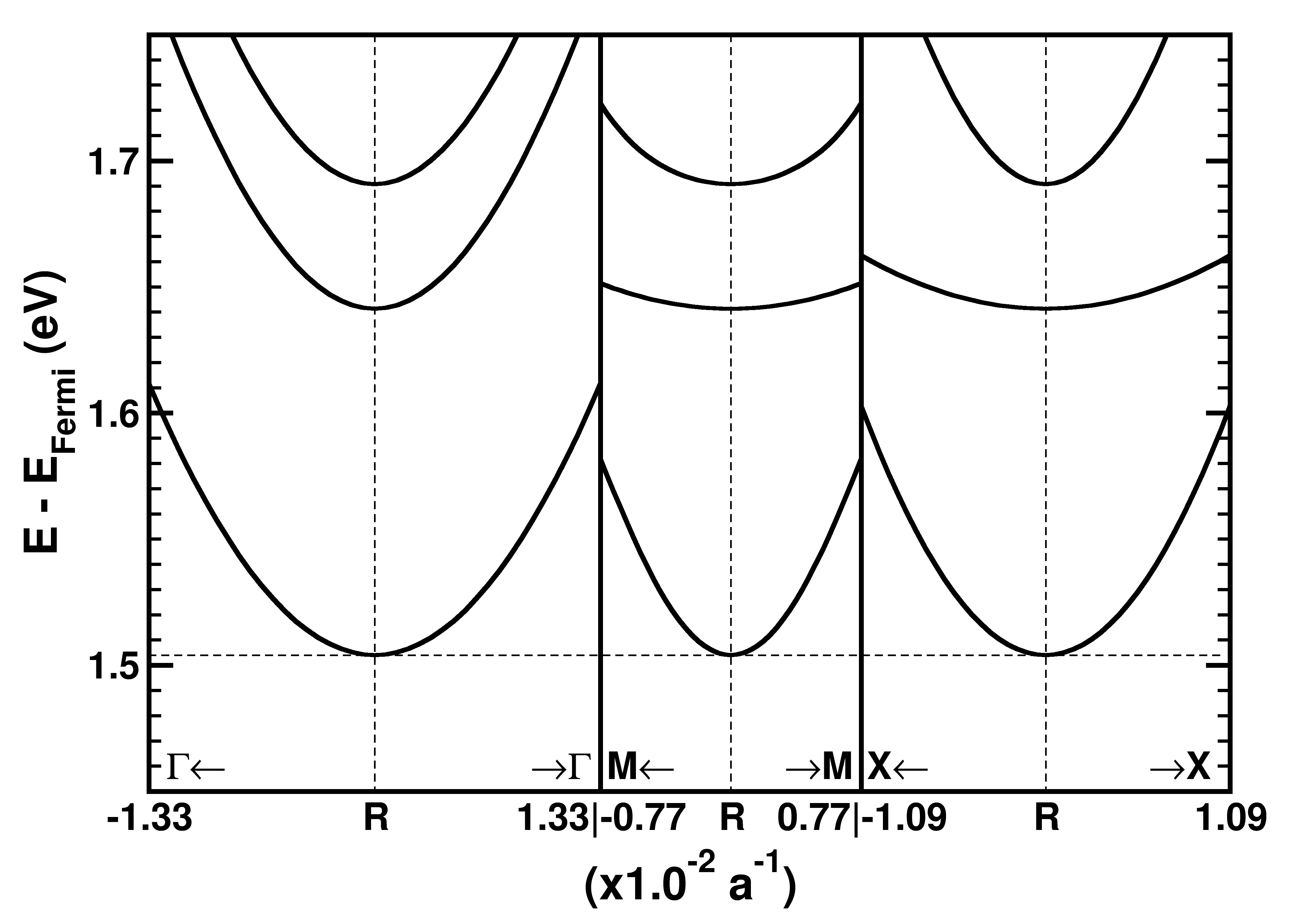}
    \caption{The CBM, CBM+1, and CBM+2 states near the $R$-point of the first Brillouin zone along three high symmetry lines, for the $\langle100\rangle$ FA orientation. The reciprocal distances are expressed in inverse lattice parameter $a^{-1}$, at PBE level of theory.}
    \label{fig:conduction_bands_PBE}
\end{figure}

The electron and hole mobilities are derived from their effective masses, to which they are inversely related via
\begin{equation}\label{eq:mobility}
\mu_x = \frac{e\tau}{m^*_x},
\end{equation}
with $\mu_x$ the electron/hole mobility, $\tau$ the mean free time, and $m_x$ the effective mass of the electron/hole. The effective masses are calculated from the local curvature of the electronic bands, obtained via a second order polynomial fit, through\cite{Wang:RScAdv2020_SOC}
\begin{equation}\label{eq:eff_mass}
    (m^*_x)^{-1} =\frac{1}{\hbar^2}\frac{\partial^2E(k)}{\partial k^2}.
\end{equation} 
As noted in the previous section, the CBM+1 and CBM+2 states are located close to the CBM at the $R$-point, giving rise to a non-negligible occupation at the PBE level. As such, they are expected to contribute to the overall sample mobility measured under working conditions. Furthermore, as can be seen in Fig.~\ref{fig:conduction_bands_PBE} (and Supplemental Information figures SI.2 and SI.3), the curvature of these bands varies between different high symmetry lines in the BZ, adding another factor to consider when comparing calculated and measured electron mobilities.
The effective hole (VBM) and electron (CBM, CBM+1, and CBM+2) masses are calculated using eq.~\ref{eq:eff_mass}, and a second-degree polynomial fit to the electronic bands. In case of the $\langle111\rangle$ FA orientation, the fit is performed for the minima near the $R$-point (\textit{cf.}, Fig.~SI.3). The results for all three FA orientations are presented in Supplemental Information Table~SI.II, while those for the $\langle100\rangle$ FA orientation are presented in Table~\ref{tab:PBE_SOC_relativemass}. The inclusion of SOC modifies the electronic structure in three important ways. Firstly, the degeneracy of the two spin channels is lifted, resulting in VBM and CBM which are shifted (symmetrically) away from the $R$-point. Secondly, the band gap is significantly reduced through a downward shift of the CBM state. As a third point, the curvature is also be affected changing the hole and electron masses.  Furthermore, in case of the $\langle111\rangle$ FA orientation, the avoided crossing of the CBM and CBM+1 states is replaced by the symmetric shift of the states near the $R$-point. Although the downward shift of the CBM due to SOC results in zero-populations of the CBM+1 and CBM+2 states, we present their curvatures for qualitative comparison with the PBE results. \review{Addition of a +U correction restores the band gap but retains the splitting between the CBM and CBM+1 states. Also the curvature of the bands (and thus masses) increases, with the average electron masses more resembling the PBE values, though showing less anisotropy similar to the PBE+SOC results.}\\
The contrasting influence of SOC on the electronic structure has direct consequences for interpreting experimentally measured mobilities. On the one hand, SOC reduces the electron effective mass by smoothing the curvature of the conduction band, which would imply higher intrinsic electron mobilities under experimental conditions. On the other hand, SOC also significantly reduces the calculated band gap, which may have introduced an artificial increase of the energetic spacing between the CBM and the higher‑lying CBM+1 and CBM+2 states. \review{As a result, SOC suppresses the thermal occupation of these higher bands in the calculations, even though in real materials these bands may be closer due to lattice distortions beyond the scope of the current work. There, such higher‑band population may still be accessible, particularly immediately after photo-excitation.\\
This means that PBE and PBE+SOC(+U) bracket two physical limits: PBE may correctly capture closely spaced conduction‑band branches but overestimate the effective masses, whereas PBE+SOC(+U) may capture the correct curvature trends and suppresses multi‑band contributions due to its larger splitting of the conduction bands.}\ Experimentally, techniques such as TRTS and TRMC probe hot‑carrier transport before full thermalization, population of higher CBM branches can still contribute to non‑parabolic transport. In contrast, steady‑state techniques such as CRPH \cite{Gunawan2019} primarily probe the SOC‑flattened, thermally-relaxed carrier distribution near the lowest CBM. Taken together, this indicates that the true experimental behavior likely lies between the PBE and PBE+SOC(+U) limits, with SOC-driven mass reduction enhancing mobility while multi‑band occupancy and FA‑orientation disorder broaden the experimental response beyond what single‑band PBE+SOC predicts. From Table~ \ref{tab:PBE_SOC_relativemass} (and SI.II) it is clear that although the inclusion of SOC gives rise to quantitative differences, the main qualitative trends of the PBE results are retained. Both show a significant dependence of the effective masses on both FA orientation and the direction in the BZ. Up to a three-(two-)fold variation is observed between different FA orientations at the PBE(PBE+SOC) level, while a variation of up to a factor four(two) is observed between BZ directions. The inclusion of SOC generally results in a reduction of the average effective masses, as well as a reduction of the variation between results. This means that even in a cubic lattice, charge transport can be highly anisotropic because of FA orientation and band direction effects. SOC tends to smooth out these differences, which partly explains why real perovskites where SOC is strong often show more uniform transport than predictions without SOC.\\
\begin{table}[!tb]
\caption{Calculated effective electron ($m^*_e$) and hole ($m^*_h$) masses for the  $\langle100\rangle$ FA orientation using PBE, (PBE+)SOC, and (PBE+)SOC+U in units $m_0$. The symmetry factor (sym) of the different BZ paths is indicated. The average and symmetry weighted average (w.avg.) masses are added as well.}
    \begin{ruledtabular}
    \begin{tabular}{l|ccccc}
        Path & sym. & VBM     & CBM     & CBM+1   & CBM+2 \\ 
             &      & $m^*_h$ & $m^*_e$ & $m^*_e$ & $m^*_e$ \\
        \hline
        \multicolumn{6}{c}{PBE}\\
        \hline
        $R-\Gamma$ & $4$ & $0.189$ & $0.243$ & $0.191$ & $0.179$ \\ 
        $R-M$      & $3$ & $0.309$ & $0.102$ & $0.881$ & $0.346$ \\ 
        $R-X$      & $6$ & $0.221$ & $0.178$ & $0.837$ & $0.128$ \\ 
        average    &     & $0.240$ & $0.174$ & $0.636$ & $0.218$ \\ 
        w.avg.     &     & $0.231$ & $0.180$ & $0.648$ & $0.194$ \\
        \hline
        \multicolumn{6}{c}{PBE+SOC}\\
        \hline
        $R-\Gamma$ & $4$ & $0.146$ & $0.113$ & $0.272$ & $0.215$   \\ 
        $R-M$      & $3$ & $0.251$ & $0.122$ & $0.210$ & $0.395$  \\ 
        $R-X$      & $6$ & $0.183$ & $0.119$ & $0.286$ & $0.209$  \\ 
        average    &     & $0.193$ & $0.118$ & $0.256$ & $0.273$ \\ 
        w.avg.     &     & $0.187$ & $0.117$ & $0.250$ & $0.254$ \\
        \hline
        \multicolumn{6}{c}{PBE+SOC+U}\\
        \hline
        $R-\Gamma$ & $4$ & $0.359$ & $0.185$ & $0.351$ & $0.268$   \\ 
        $R-M$      & $3$ & $1.074$ & $0.189$ & $0.266$ & $0.460$  \\ 
        $R-X$      & $6$ & $0.426$ & $0.185$ & $0.386$ & $0.237$  \\ 
        average    &     & $0.620$ & $0.186$ & $0.334$ & $0.322$ \\ 
        w.avg.     &     & $0.554$ & $0.186$ & $0.348$ & $0.298$ \\
    \end{tabular}
    \end{ruledtabular}
\label{tab:PBE_SOC_relativemass}
\end{table}
The results presented in Table~\ref{tab:PBE_SOC_relativemass} are comparable to the results obtained by Wang \textit{et al.} for the $\langle100\rangle$ FA orientation, and also indicate that their effective electron mass for PBE may be obtained from the CBM+1 state.\cite{Wang:RScAdv2020_SOC}\\
\review{The observation that the effective masses show a dependence on the orientation in the first BZ is of importance for the experimental context. Because practical applications generally make use of a polycrystalline (thin) film, with many differently oriented individual crystallites, a specific real-space orientation will correspond to many different orientations in the BZ (of a theoretical single crystal model). As such, the effective charge transport should reflect this. For our current proof-of-principles, we assume a fully randomly oriented polycrystalline sample where no single crystallographic direction dominates. We therefore average over the different high-symmetry directions taking the symmetry of the BZ into account through the symmetry multiplication factor(sym). We can derive orientation- and band-weighted averages of effective hole and electron masses, providing estimates that approximate experimental conditions. This is done by averaging the masses over the BZ, and weighing them according to the temperature dependent population of the associated CBM states ($f_{CBM_i}$), and the population of the different possible FA orientations ($f_{FA}^{sym}(or)$) within the host system:}
\begin{equation}\label{eq:integrMass}
    m_e = \sum_{FA_{or}}{f^{sym}_{FA}(or) \sum_{CBM_i}{f_{CBM_i} \int_{BZ}{m^*_x d\Omega}} }.
\end{equation}
\review{It should be noted that in real samples there may exist a narrower distribution of crystallite orientations around a specific crystallographic orientation, such as for example $\langle111\rangle$.\cite{ZhangMeng:SciRep2018} This non-uniform distribution can be accounted for in eq.~\ref{eq:integrMass} through the introduction of an orientation-dependent weighting factor, derived from the distribution of crystallite orientations, in the integration over the BZ orientations. However, this goes beyond the scope of the current work, as it strongly depends on the specific details of the considered experimental sample.}\\
Under our assumption of a uniform distribution of crystallite orientations, this leads to an estimated effective hole mass of $0.272$ $m_0$ ($0.228$ $m_0$/$0.504$ $m_0$) and an effective electron mass of $0.393$ $m_0$ ($0.143$ $m_0$/$0.209$ $m_0$) using PBE (PBE+SOC/+SOC+U). 
Non-weighted averages are given for comparison, showing non-negligible differences between the two (\textit{cf.}, Table~SI.II and summarizing Table SI.III).\\
\review{To put these calculated effective masses in the context of experimentally measured charge transport, we compare our orientation- and band-weighted values to mobility ranges typically reported for FA-based perovskite thin films. As an illustration, we use the classical relation $\mu_x = e\tau/m_x^*$ with an assumed scattering times in the order of $1$--$3$ fs around room temperature,\cite{KarakusM:JPhysChemLett15_MAPbI3scattertau} as extracted from terahertz and transient techniques for lead-halide perovskites. Using the lowest and highest averaged electron masses of $0.143$ (PBE+SOC) and $0.393$ (PBE) $m_0$ in eq.~\ref{eq:mobility} gives $12.3$--$36.9$ and $4.5$--$13.4$ cm$^{2}$ V$^{-1}$ s$^{-1}$, respectively. The threefold variation in the estimated mobilities directly relates to the assumed scattering time. This approximation assumes a constant relaxation time and temperature independence, following the approach used by Motta \textit{et al.}\cite{Mobilities_prediction_MAPbI3} to predict mobilities in MAPbI$_3$. These results can be compared, for example, to the experimentally observed mobilities by Gunawan et al.\cite{Gunawan2019} who reported electron mobilities of $7$--$26$ cm$^{2}$ V$^{-1}$ s$^{-1}$ in FA‑based devices measured via carrier‑resolved photo‑Hall (CRPH). In this technique, orientation and band-averaging are inherent. The results of PBE+SOC coincide with the window of mobilities observed experimentally with an assumed scattering time of $1$--$3$ fs. This may be an indication that PBE+SOC captures the correct curvature trends. Similarly, ultra-fast optical experiments like TRTS and TRMC, such as from Herz and co-workers, consistently find early-time mobilities in the $20$--$50$ cm$^{2}$ V$^{-1}$ s$^{-1}$ range for hybrid iodide perovskites, including FA-rich compositions.\cite{mobilities2017} Furthermore, Kubota \textit{et al.}\cite{KubotaD:ACSApplMaterInter2024} report an electron-hole mobility asymmetry of $7:3$ in line with the ratio's for electron and hole masses obtained using SOC. This indicates that our obtained masses are compatible with state-of-the-art experimental observations. However, although the estimated mobilities are of the same order of magnitude as the experimental observations, an independent determination of the momentum-relaxation times is required for a quantitative comparison and to assess the accuracy of the calculated effective masses.}\\ 
\review{For the electron and hole masses it is worth noting that for a fully rigorous account, direction in the BZ and population in CBM states depend on T via temperature dependent lattice expansion/contraction and the different FA orientations, which falls beyond the scope of the current work.}\ However, the impact on the final results is expected to be smaller than that of the inclusion of SOC. SOC has only a limited influence on the effective hole mass, while it reduces the effective electron mass by more than a factor of two. However, the strong underestimation of the experimental band gap should be a cause for caution\review{, though it may be corrected through the use of an appropriate U$=9$ eV applied on the Pb $p$-states. These results indicate that further research into the modeling of the FAPbI$_3$ electronic structure is needed, considering also other structural aspects beyond the FA orientation.}

\section{Conclusion}\label{sec:conclusion}
This study demonstrates that the orientation of the FA molecule has a significant effect on the electronic structure of FAPbI$_3$.\review{A Hubbard-U parametrization (U$=9$ eV for Pb $p$-states) was performed, allowing for the PBE+SOC+U calculations on the FAPbI$_3$ system reproducing the experimental band gap while including spin orbit coupling}. For PBE, PBE+SOC\review{, and PBE+SOC+U calculations}, a variation of $0.2$ eV in the electronic band gap is observed. Furthermore, we note that the CBM+1 and CBM+2 states are located close to the CBM (if no spin-orbit coupling is considered), indicating these states may also contain a significant population under normal working conditions. For the $\langle100\rangle$ FA orientation, the CBM+1 state is expected to account for $>20$\% of the population at room temperature.\\
Although the inclusion of spin-orbit coupling results in a quantitative change of the effective masses, the variation in results between the different FA orientations remains significant. Furthermore, the effective masses also show a significant variation between different high-symmetry paths in the first Brillouin zone. Using the PBE functional, the largest variation is seen for the CBM+1 state of the $\langle100\rangle$ FA orientation. Here, the effective electron mass along $R-\Gamma$ is only $0.191$ $m_0$, while along $R-M$ and $R-X$ $0.881$ and $0.837$ $m_0$ is found. These results show that when studying the electronic structure or mobilities of FAPbI$_3$, it is important to consider the different FA orientations as the electronic structure strongly depends on it. Consequently, charge transport is intrinsically direction-dependent, with significantly faster transport expected along the $R-\Gamma$ direction than along the $R-M$ and $R-X$. Such anisotropy highlights that experimental mobilities may represent an average over multiple directions, whereas theoretical predictions reveal strong directional dependence. By considering the variations in the effective masses due to the orientation in the first Brillouin zone, the potential population of the three states near the CBM, and the FA orientation, we estimate an effective electron mass of $0.393$ $m_0$ ($0.143$ $m_0$\review{/ $0.209$ $m_0$}) and hole mass of $0.272$ $m_e$ ($0.228$ $m_e$\review{/ $0.504$ $m_0$}) in the FAPbI$_3$ using the PBE (PBE+SOC\review{/+SOC+U}) functional.

\section*{Conflict of interest.}
There are no conflicts to declare.

\section*{Author Contributions.}
Bram Makowski: Methodology, Investigation, Data Curation, Formal Analysis, Writing - original draft; 
Aslihan Babayigit: Supervision, Validation, Writing--review \& editing;
Jonathan Parion: Conceptualization, Supervision, Writing--review \& editing;
Bart Vermang: Supervision, Writing--review \& editing;
Danny E.P. Vanpoucke: Conceptualization, Formal Analysis, Resources, Supervision, Writing--review \& editing.

\section*{Data availability}
Data supporting the findings of this study are provided as Supplemental Information (SI). The data consists of the PBE optimized structures in cif format, and a supplemental information file containing convergence curves, electronic band structures, structural parameters and selection of FA orientations, discussion of the PBE+SOC+U parametrization, and derived electron and hole masses for the different FA orientations and methods. Supplemental Information is available via doi: *ToBeAddedOnPublicationByPublisher**.

\section*{Acknowledgement}
\indent The computational resources and services used in this work were provided by the VSC (Flemish Supercomputer Center), funded by the Research Foundation Flanders (FWO) and the Flemish Government – department WEWIS, grant numbers 2025\_098 and 2026\_058. J.P. and A.H.B acknowledge financial support from the Research Foundation Flanders (FWO) under grants 1S01525N and 1297525N.


%

\clearpage


\setcounter{figure}{0}
\setcounter{table}{0}

\renewcommand{\thefigure}{SI.\arabic{figure}}
\renewcommand{\thetable}{SI.\Roman{table}}
\renewcommand{\thesection}{SI.\arabic{section}}
\renewcommand{\thesubsection}{\thesection.\arabic{subsection}}


\onecolumngrid
\widetext
\begin{center}
\textbf{\large Supplemental Information for ``A First-Principles Study of the Orientation induced Effective Carrier Mass Anisotropy in FAPbI$_3$''\\}

\text{Bram Makowski$^{1}$, Aslihan Babayigit$^{2,3,4}$, Jonathan Parion$^{2,3,4,5}$, Bart Vermang$^{2,3,4}$, and Danny E. P. Vanpoucke$^{1,4}$}\\
\textit{$^{1}$ Hasselt University, Institute for Materials Research (IUMAT), Quantum \& Artificial inTelligence design Of Materials (QuATOMs), Martelarenlaan 42, B-3500 Hasselt, Belgium\\}
\textit{$^{2}$ Hasselt University, Institute for Materials Research (IUMAT), Martelarenlaan 42, B-3500 Hasselt, Belgium\\}
\textit{$^{3}$ Energyville, IUMAT, Thor Park 8320, 3600 Genk, Belgium\\}
\textit{$^{4}$ imec, IUMAT, Wetenschapspark 1, B-3590 Diepenbeek, Belgium\\} 
\textit{$^{5}$ Department of Electronics and Information Systems, Ghent University, Technology Park 126, 9052 Zwijnaarde, Belgium\\}
\text[Corresponding author: ]{Danny.Vanpoucke@UHasselt.be\\}
\date{today}
\end{center}

\tableofcontents
\newpage

\section{Supplemental Information}
\subsection{Convergence tests}
\begin{figure}[!htb]
    \centering
    \includegraphics[width=0.45\textwidth]{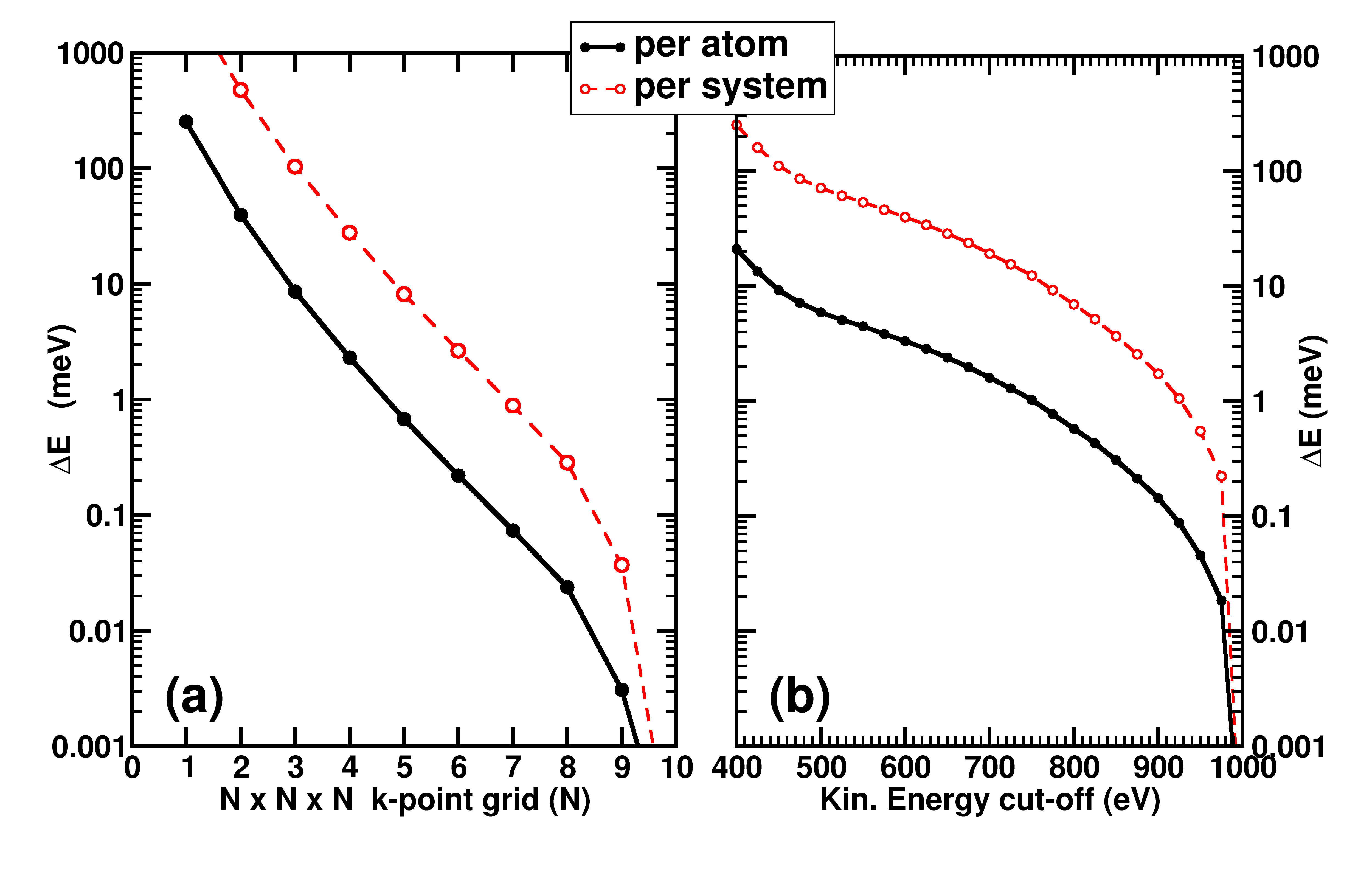}
    \caption{\review{K-point (a) and kinetic energy cut-off (b) convergence tests for the FAPbI$_3$ system, using the PBE functional. Energies are given relative to the largest k-point set and highest kinetic energy cut-off, respectively. For the k-point convergence test, the kinetic energy cut-off was fixed at $600$ eV, while for the kinetic energy cut-off a $7\times7\times7$ k-point set was used. Values are provided for both the full system and per atom.}}
    \label{fig:KEConv}
\end{figure}
\newpage

\subsection{electronic structure}
\begin{figure}[!htb]
    \centering
    \includegraphics[width=0.45\textwidth]{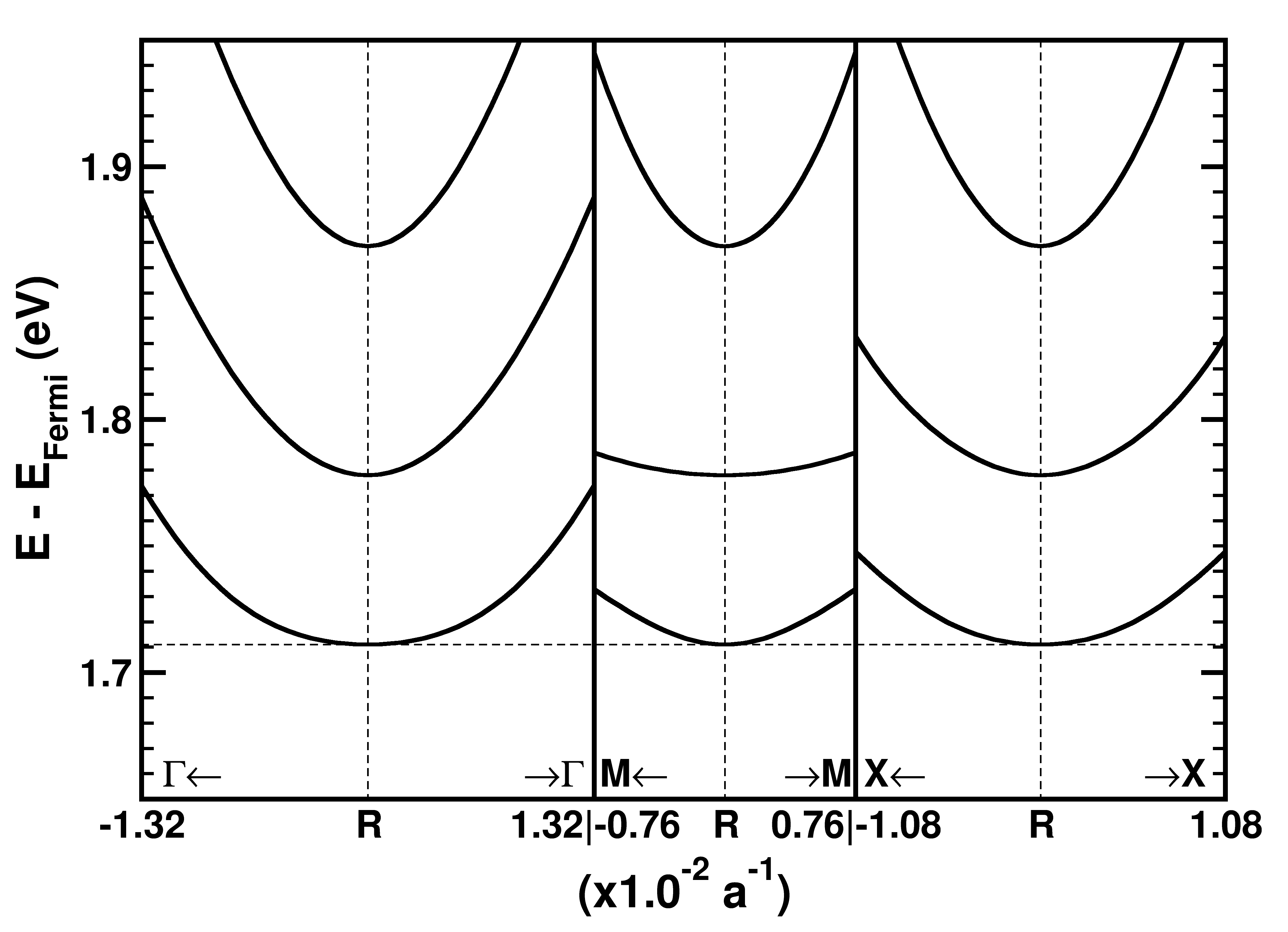}
    \caption{Electronic band structure near the $R$-point of the first Brillouin zone for the $\langle110\rangle$ oriented FA.}
    \label{fig:110_PBE_CBM}
\end{figure}

\begin{figure}[!htb]
    \centering
    \includegraphics[width=0.45\textwidth]{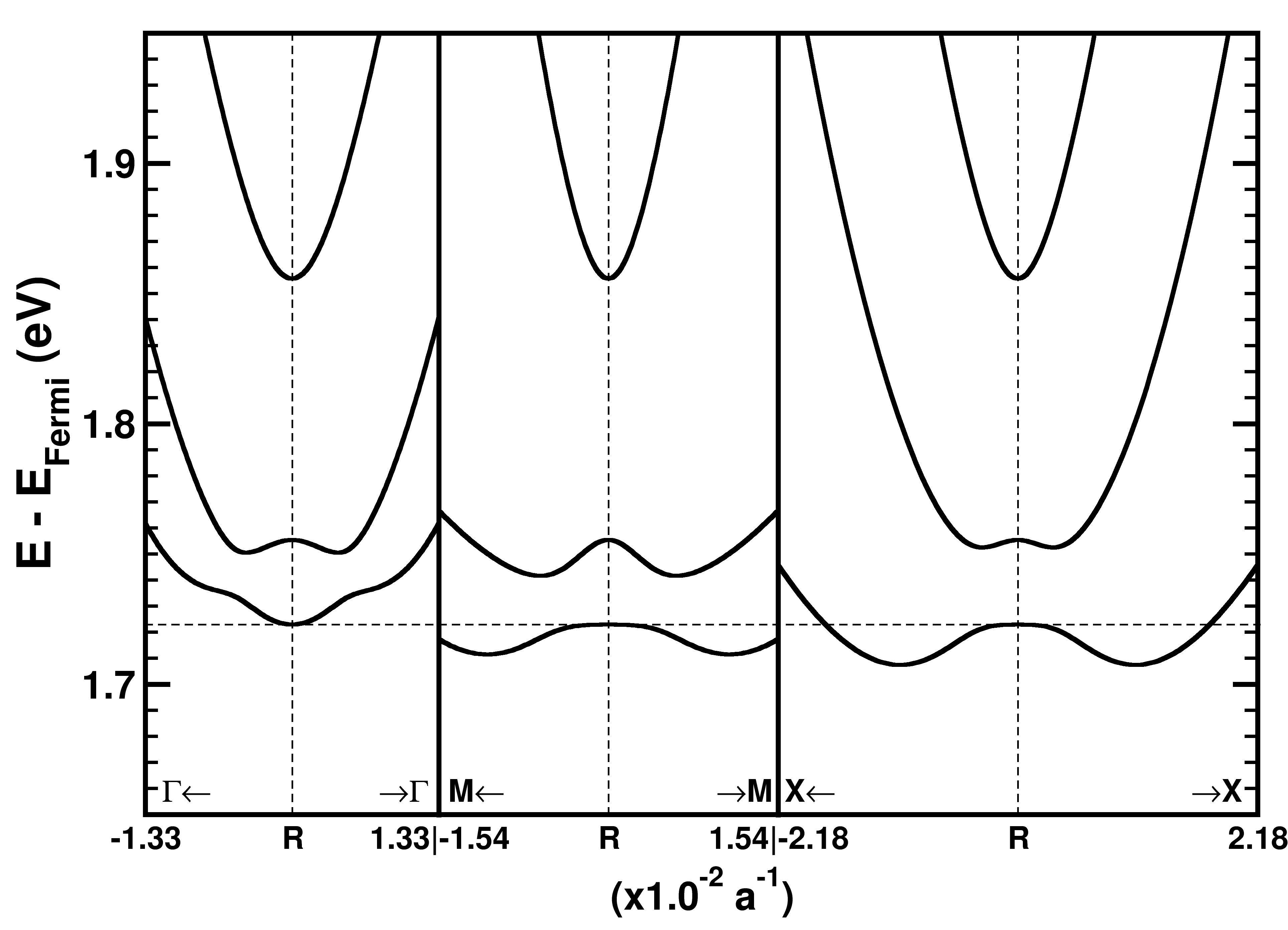}
    \caption{Electronic band structure near the $R$-point of the first Brillouin zone for the $\langle111\rangle$ oriented FA.}
    \label{fig:111_PBE_CBM}
\end{figure}
\newpage

\subsection{Structural parameters and PBE+SOC+U parameterization}
\begin{table*}[!htb]
    \centering
    \caption{Structural parameters, formation energy ($E_f$) and band gap (BG) at the $R$-point of the optimized structures.}\label{table:FAPbIgeom}
    \begin{ruledtabular}
    \begin{tabular}{l|ccccccrcc}
        method & FA orientation &  Vol      & a     & $\hat{\mathrm{PbI}}_{\langle100\rangle}$ & $\hat{\mathrm{PbI}}_{\langle010\rangle}$ & $\hat{\mathrm{PbI}}_{\langle001\rangle}$ & $\alpha$ & $E_f$ & BG\\
               &                & (\AA$^3$) & (\AA) & ($\circ$) & ($\circ$) & ($\circ$) & ($\circ$) & (eV) & (eV) \\
         \hline
         PBE & $\langle100\rangle$ & $274.101$ & $6.496$ & $179.6$ & $180.0$ & $173.2$ &  $0.0$ & $-1.281$ & $1.504$\\
         PBE & $\langle110\rangle$ & $280.317$ & $6.545$ & $176.8$ & $176.8$ & $168.2$ & $31.2$ & $-1.418$ & $1.723$\\
         PBE & $\langle111\rangle$ & $274.767$ & $6.501$ & $173.2$ & $172.4$ & $168.0$ & $23.3$ & $-1.421$ & $1.724$\\
         \hline
     PBE+SOC & $\langle100\rangle$ & $275.595$ & $6.508$ & $177.2$ & $180.0$ & $171.4$ &  $0.0$ & $-1.298$ & $0.504$\\
     PBE+SOC & $\langle110\rangle$ & $282.986$ & $6.565$ & $175.5$ & $175.6$ & $166.3$ & $31.5$ & $-1.437$ & $0.767$\\
     PBE+SOC & $\langle111\rangle$ & $276.512$ & $6.515$ & $171.0$ & $170.6$ & $168.2$ & $23.5$ & $-1.436$ & $0.723$\\
         \hline
     PBE+SOC+U & $\langle100\rangle$ & $275.595$$^\dag$ & $6.508$$^\dag$ & $175.3$ & $180.0$ & $175.4$ &  $0.0$ & - & $1.447$\\
     PBE+SOC+U & $\langle110\rangle$ & $282.986$$^\dag$ & $6.565$$^\dag$ & $178.1$ & $177.7$ & $169.7$ & $33.2$ & - & $1.604$\\
     PBE+SOC+U & $\langle111\rangle$ & $276.512$$^\dag$ & $6.515$$^\dag$ & $172.2$ & $172.7$ & $163.3$ & $23.9$ & - & $1.719$\\
    \end{tabular}
    \end{ruledtabular}
    \begin{flushleft}
    $\hat{\mathrm{PbI}}_{x}$: The Pb-I-Pb angle along the $x$ lattice direction.\\
    $\alpha$: Tilt angle of the FA molecule with regard to the FA-orientation plane.\\
    $E_f$: Formation energy of the system with regard to dissociation into formamidinium-I complex and bulk PbI$_2$.\\
    $^\dag$: The volume and lattice parameters of the SOC+U systems are kept fixed from the SOC calculations, as DFT+U is known to also significantly influence these.
    \end{flushleft}
\end{table*}

\begin{figure}[!htb]
    \centering
    \includegraphics[width=0.9\textwidth]{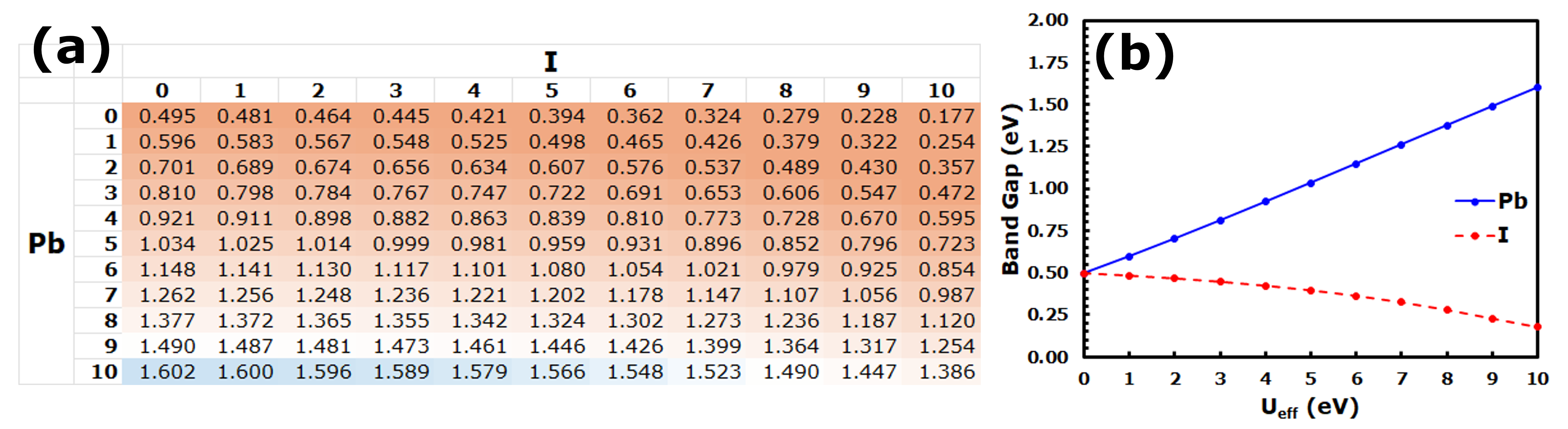}
    \caption{\review{(a) Calculated band gap for varying combinations of effective Hubbard U parameter applied to the Pb and I $p$-states using the FAPbI$_3$ system with $\langle100\rangle$ FA orientation. (b) Evolution of the band gap as function of the effective Hubbard U parameter applied to either the Pb or I $p$ states only.}}
    \label{fig:PBE+SOC+UParam}
\end{figure}
\paragraph{FA cation orientations as representations of the rotational phase space}
\review{Although the FA cation may rotate freely at room temperature, the potential energy surface (PES) of these rotations will not be entirely flat but will contain a set of local minima separated by (small) barriers. As a result, not all possible orientations will be equally populated. Regions of the PES near the local minima will show higher populations while those near the barriers will show lower populations. 
Since the host PbI lattice has a cubic symmetry, and the FA cation is flat, we selected high symmetry planes associated with a cube (\textit{i.e.}, $\langle100\rangle$, $\langle110\rangle$, and $\langle111\rangle$) as starting locations for the FA cation to identify local minima. During relaxation, the FA cation was allowed to rotate freely, which resulted in a limited off-plane tilting, presented as $\alpha$ in Table \ref{table:FAPbIgeom} As such, we identified true local minima. In one calculation experiment, the FA cation was manually tilted back into the plane after which a new relaxation was allowed. Since the FA rotated back to its original position, this supports the assumption these are not numerical artifacts due to a very flat PES. In addition, these calculations also provided an energy difference of 70 meV between the two configurations, three times the size of $k_B T$ at room temperature. This thus indicates that the barriers between local minima will be sufficiently large to give rise to small populations at room temperature, while giving an increased weight to configurations near the local minima.\\
Since the relaxed structures can still be associated with the selected planes, they can also be associated with local minima in the PES. By considering the number of symmetry-equivalent cases of each of the three planes (sym-factor in Table~I of the manuscript) we can consider all symmetry equivalent local minima in our weighing. This, however, remains a first order approximation, with the local minimum configuration representing the entire ``basin''
of configurations. Within the same basin, we expect the electronic structure to be very similar to that of the local minimum. The different local minima, on the other hand, provide potential access to the most different electronic band structures, and thus represent the largest impact and modification of the electron and hole masses. In the current work, we assume the basins to be comparable in size, though the curvature of the PES around these local minima may differ, resulting in different accessible basin sizes in the phase space at the same temperature. A detailed investigation of this phase space falls outside the scope of the current work. Despite these limitations, we believe that at room temperature, the selected high symmetry planes provide a good first approximation of the distribution of FA orientations.
}

\paragraph{Parametrisation of PBE+SOC+U}
\review{Using the pure PBE functional results in a perfect agreement of the calculated band gap of FAPbI$_3$ ($1.5$ eV, \textit{cf.}, Table \ref{table:FAPbIgeom}) with the experimentally observed value of $1.45$-$1.53$ eV.\cite{Liu:AdvFunctMat2017, WangPan:JPhysChemLett2017, ZhengZiwei:ChemSci2022_FAPbIvsMAPbI, HuJ:SolarPRL23} However, as these perovskites contain the heavy metal Pb, the consideration of spin-orbit coupling (SOC) effects is needed. Their introduction gives rise to a significant decrease of the band gap, as seen in Table \ref{table:FAPbIgeom}. To open up the band gap, we propose the application of an effective Hubbard U correction to the $p$-states of the Pb and/or I ions, as these govern the conduction band minimum and valence band maximum, respectively. To our knowledge, there exists no parameterization of the FAPbI$_3$ perovskite. In the past, Welch \textit{et al}.\cite{WelchE:AIPAdvances_MAPbI+U} applied DFT+U in combination with SOC on the iodine p-states of the MAPbI$_3$ system, aimed at the modeling of polarons, using a U in the range of $6$ to $8$ eV. Also, for other group IV elements, the application of a DFT+U approach applied on the $p$-states allowed for the accurate reproduction of higher-level electronic band structures.\cite{VanpouckeDEP:DiamRelatMater2017}\\ 
In this work, we aim to increase the band gap of the PBE+SOC calculations. Because in this work the $\langle100\rangle$ oriented FA gives rise to the smallest band gap of $1.5$/$0.5$ eV at the PBE/PBE+SOC level, we use this system for the parameterization. We consider an effective +U correction on both the Pb and I p-states as these contribute strongly to the valence and conduction bands. Since the band gap is located at the R-point, the k-point grid sampling the first Brillouin zone is extended to explicitly include the eight symmetric copies of this high symmetry point. As seen in figure \ref{fig:PBE+SOC+UParam}b, the presence of an effective Hubbard U correction for the Pb $p$-states linearly increases the band gap, while application on the I $p$-states results in a non-linear decrease. Although many combinations of effective U corrections are possible (\textit{cf.}, figure \ref{fig:PBE+SOC+UParam}a), we aim to keep the corrections as limited as possible. Therefore, we choose to only apply a +U correction on the Pb $p$-states with a value of U$=9$ eV, resulting in a band gap of $1.49$ eV, in excellent agreement with the experimental observations. Because it is well known that the application of a +U correction also influences the lattice parameter, we fix the system volumes at those of the PBE+SOC calculations.}

\subsection{Effective electron and hole masses.}

\begin{table}[!htb]
    \centering
    \caption{Calculated effective electron ($m^*_e$) and hole ($m^*_h$) masses for the  different FA orientation using PBE and (PBE+)SOC in units $m_0$. The symmetry factor (sym) of the different BZ paths is indicated.}
    \begin{ruledtabular}
    \begin{tabular}{ll|ccccc}
    \hline
        FA orient. & Path & sym. & VBM     & CBM     & CBM+1   & CBM+2 \\ 
                   &      &      & $m^*_h$ & $m^*_e$ & $m^*_e$ & $m^*_e$ \\
        \hline
        \multicolumn{7}{c}{PBE}\\
        \hline
        $\langle100\rangle$ & $R-\Gamma$ & $4$ & $0.189$ & $0.243$ & $0.191$ & $0.179$ \\ 
        $\langle100\rangle$ & $R-M$      & $3$ & $0.309$ & $0.102$ & $0.881$ & $0.346$ \\ 
        $\langle100\rangle$ & $R-X$      & $6$ & $0.221$ & $0.178$ & $0.837$ & $0.128$ \\ 
        average             &            &     & $0.240$ & $0.174$ & $0.636$ & $0.218$ \\ 
        w.avg.              &            &     & $0.231$ & $0.180$ & $0.648$ & $0.194$ \\
        $\langle110\rangle$ & $R-\Gamma$ & $4$ & $0.265$ & $0.508$ & $0.234$ & $0.140$ \\ 
        $\langle110\rangle$ & $R-M$      & $3$ & $0.312$ & $0.339$ & $0.980$ & $0.117$ \\ 
        $\langle110\rangle$ & $R-X$      & $6$ & $0.276$ & $0.507$ & $0.327$ & $0.124$ \\ 
        average             &            &     & $0.284$ & $0.451$ & $0.514$ & $0.127$ \\ 
        w.avg.              &            &     & $0.281$ & $0.469$ & $0.449$ & $0.129$ \\
        $\langle111\rangle$ & $R-\Gamma$ & $4/4/8/4$   & $0.286$ & $0.292$ & $0.144$ & $0.093$ \\ 
        $\langle111\rangle$ & $R-M$      & $3/6/6/3$   & $0.277$ & $0.502$ & $0.273$ & $0.056$ \\ 
        $\langle111\rangle$ & $R-X$      & $6/12/12/6$ & $0.275$ & $0.444$ & $0.221$ & $0.071$ \\ 
        average             &            &             & $0.279$ & $0.412$ & $0.213$ & $0.073$ \\ 
        w.avg.              &            &             & $0.279$ & $0.432$ & $0.209$ & $0.074$ \\
        \hline
        \multicolumn{7}{c}{$r^2$SCAN}\\
        \hline
        $\langle111\rangle$ & $R-\Gamma$ & $4/4/8/4$   & $0.286$ & $0.308$ & $0.184$ & $0.099$ \\ 
        $\langle111\rangle$ & $R-M$      & $3/6/6/3$   & $0.278$ & $0.567$ & $0.304$ & $0.059$ \\ 
        $\langle111\rangle$ & $R-X$      & $6/12/12/6$ & $0.279$ & $0.492$ & $0.263$ & $0.075$ \\ 
        average             &            &             & $0.281$ & $0.456$ & $0.250$ & $0.078$ \\ 
        w.avg.              &            &             & $0.281$ & $0.479$ & $0.248$ & $0.079$ \\
        \hline
        \multicolumn{7}{c}{PBE+SOC}\\
        \hline
        $\langle100\rangle$ & $R-\Gamma$ & $8$ & $0.146$ & $0.113$ & $0.272$ & $0.215$  \\ 
        $\langle100\rangle$ & $R-M$      & $6$ & $0.251$ & $0.122$ & $0.210$ & $0.395$  \\ 
        $\langle100\rangle$ & $R-X$      & $12$& $0.183$ & $0.119$ & $0.286$ & $0.209$  \\ 
        average             &            &     & $0.193$ & $0.118$ & $0.256$ & $0.273$ \\ 
        w.avg.              &            &     & $0.187$ & $0.117$ & $0.250$ & $0.254$ \\
        $\langle110\rangle$ & $R-\Gamma$ & $8$       & $0.222$ & $0.147$ & $0.362$ & $0.200$  \\ 
        $\langle110\rangle$ & $R-M$      & $3/6/6/6$ & $0.254$ & $0.147$ & $0.324$ & $0.196$  \\ 
        $\langle110\rangle$ & $R-X$      & $12$      & $0.232$ & $0.147$ & $0.429$ & $0.191$  \\ 
        average             &            &           & $0.236$ & $0.147$ & $0.371$ & $0.196$ \\ 
        w.avg.              &            &           & $0.233$ & $0.147$ & $0.384$ & $0.195$ \\
        $\langle111\rangle$ & $R-\Gamma$ & $8$ & $0.258$ & $0.146$ & $0.514$ & $0.131$  \\ 
        $\langle111\rangle$ & $R-M$      & $6$ & $0.224$ & $0.174$ & $0.510$ & $0.101$  \\ 
        $\langle111\rangle$ & $R-X$      & $12$& $0.236$ & $0.146$ & $0.457$ & $0.119$  \\ 
        average             &            &     & $0.239$ & $0.155$ & $0.494$ & $0.117$ \\ 
        w.avg.              &            &     & $0.240$ & $0.166$ & $0.487$ & $0.119$ \\
        \hline
        \multicolumn{7}{c}{PBE+SOC+U}\\
        \hline
        $\langle100\rangle$ & $R-\Gamma$ & $8$ & $0.359$ & $0.185$ & $0.351$ & $0.268$  \\ 
        $\langle100\rangle$ & $R-M$      & $6$ & $1.074$ & $0.189$ & $0.266$ & $0.460$  \\ 
        $\langle100\rangle$ & $R-X$      & $12$& $0.426$ & $0.185$ & $0.386$ & $0.237$  \\ 
        average             &            &     & $0.620$ & $0.186$ & $0.334$ & $0.322$ \\ 
        w.avg.              &            &     & $0.554$ & $0.186$ & $0.348$ & $0.298$ \\
        $\langle110\rangle$ & $R-\Gamma$ & $8$       & $0.428$ & $0.200$ & $0.440$ & $0.227$  \\ 
        $\langle110\rangle$ & $R-M$      & $3/6/6/6$ & $0.719$ & $0.208$ & $0.391$ & $0.276$  \\ 
        $\langle110\rangle$ & $R-X$      & $12$      & $0.461$ & $0.200$ & $0.381$ & $0.234$  \\ 
        average             &            &           & $0.536$ & $0.203$ & $0.404$ & $0.246$ \\ 
        w.avg.              &            &           & $0.446$ & $0.202$ & $0.401$ & $0.242$ \\
        $\langle111\rangle$ & $R-\Gamma$ & $8$ & $0.573$ & $0.223$ & $0.438$ & $0.096$  \\ 
        $\langle111\rangle$ & $R-M$      & $6$ & $0.625$ & $0.247$ & $0.374$ & $0.032$  \\ 
        $\langle111\rangle$ & $R-X$      & $12$& $0.549$ & $0.227$ & $0.360$ & $0.095$  \\ 
        average             &            &     & $0.582$ & $0.232$ & $0.391$ & $0.074$ \\ 
        w.avg.              &            &     & $0.574$ & $0.230$ & $0.387$ & $0.081$ \\
    \end{tabular}
    \end{ruledtabular}
\label{tab:Full_table_SOC_and_PBE}
\end{table}

\begin{table}[!htb]
    \centering
    \caption{The symmetry weighted average effective masses over the high-symmetry paths in $m_0$.}
    \begin{ruledtabular}
    \begin{tabular}{l|cccc}
        FA Orientation & VBM & CBM  & CBM+1 & CBM+2 \\ 
    \hline
    \multicolumn{5}{c}{PBE}\\    
    \hline
        $\langle100\rangle$ & $0.231$ & $0.180$ & $0.648$ & $0.194$ \\ 
        $\langle110\rangle$ & $0.281$ & $0.469$ & $0.449$ & $0.129$ \\ 
        $\langle111\rangle$ & $0.279$ & $0.432$ & $0.209$ & $0.074$ \\ 
    \hline
    \multicolumn{5}{c}{PBE+SOC}\\    
    \hline
        $\langle100\rangle$ & $0.187$ & $0.117$ & $0.250$ & $0.254$ \\ 
        $\langle110\rangle$ & $0.233$ & $0.147$ & $0.384$ & $0.195$ \\ 
        $\langle111\rangle$ & $0.240$ & $0.166$ & $0.487$ & $0.119$ \\ 
    \hline
    \multicolumn{5}{c}{PBE+SOC+U}\\    
    \hline
        $\langle100\rangle$ & $0.554$ & $0.186$ & $0.348$ & $0.298$ \\ 
        $\langle110\rangle$ & $0.446$ & $0.202$ & $0.401$ & $0.242$ \\ 
        $\langle111\rangle$ & $0.574$ & $0.230$ & $0.387$ & $0.081$ \\ 
    \end{tabular}
    \end{ruledtabular}
    \label{Results_for_all_directions}
\end{table}

\newpage


%

\end{document}